\documentclass[fleqn,12pt]{article}
\usepackage[a4paper,margin=2.5cm]{geometry}
\usepackage[utf8]{inputenc}
\usepackage[T1]{fontenc}
\usepackage{textcomp}
\usepackage{newunicodechar}
\usepackage{graphicx}
\usepackage{float}
\usepackage{amsmath}
\usepackage{newtxtext,newtxmath}
\usepackage{booktabs}
\usepackage{array}
\usepackage{caption}
\usepackage[numbers,super,sort&compress]{natbib}

\newunicodechar{λ}{\ensuremath{\lambda}}
\newunicodechar{°}{\textdegree{}}
\newunicodechar{†}{\dag{}}
\newunicodechar{⁻}{\textsuperscript{$-$}}
\newunicodechar{¹}{\textsuperscript{1}}
\newunicodechar{²}{\textsuperscript{2}}
\newunicodechar{é}{\'e}
\newunicodechar{≤}{\ensuremath{\leq}}
\newunicodechar{≥}{\ensuremath{\geq}}
\newunicodechar{×}{\ensuremath{\times}}
\newunicodechar{≈}{\ensuremath{\approx}}
\newunicodechar{ŷ}{\ensuremath{\hat{y}}}
\newunicodechar{Δ}{\ensuremath{\Delta}}

\title{Improved resilience estimates show diverging trends in tropical forest properties}

\author{\begin{minipage}{0.95\textwidth}\centering
Hoong Chen Teo\textsuperscript{1,2,*}, Lana L. Blaschke\textsuperscript{1,2}, Zhen Qian\textsuperscript{1,2}, Sebastian Bathiany\textsuperscript{1,2}, Niklas Boers\textsuperscript{1,2,*}\\[6pt]
{\small \textsuperscript{1}Munich Climate Center and Earth System Modelling Group, Department of Aerospace and Geodesy, TUM School of Engineering and Design, Technical University of Munich, Munich, Germany\\[2pt]
\textsuperscript{2}Complexity Science, Potsdam Institute for Climate Impact Research, Potsdam, Germany\\[2pt]\textsuperscript{*}Corresponding authors: hc.teo@tum.de, n.boers@tum.de}
\end{minipage}}
\date{}

\begin{document}
\maketitle

\begin{abstract}
\normalsize
Tropical forests are major carbon sinks and biodiversity hotspots. Emerging evidence indicates that climate and environmental change reduces their resilience, measured as the post-disturbance recovery rate. Resilience changes are commonly inferred from critical slowing down (CSD) indicators computed from natural vegetation fluctuations, but these indicators correlate only moderately with observed recovery rates and can be biased in multi-instrument satellite products. Here we show that directly predicting resilience from environmental variables with machine learning provides more reliable estimates of tropical forest resilience. Random forest models using climate and environmental variables predict vegetation state (Pearson's \textit{r} = 0.65-0.87) and empirical recovery rates (\textit{r} = 0.29-0.61) of three optical and three microwave-derived vegetation products, outperforming the best CSD indicator for every product (\textit{r} = 0.02-0.33). Over 1989-2023, predicted resilience trends under warming and atmospheric drying diverge between vegetation variables, with increasing resilience across 60-83\% of grid cells in canopy greenness and photosynthesis products, but decreasing resilience across 60-85\% in vegetation water content and aboveground biomass products. This divergence holds across most Amazon and African forests, with the models linking the decreases more to temperature than precipitation trends. Resilience assessments therefore need to consider different responses of tropical forest properties to environmental change.
\end{abstract}

\section{Introduction}

Tropical forests are a major component of the natural carbon sink \citep{hubau2020asynchronous,sullivan2020longterm}, support high biodiversity \citep{gibson2011primary}, and provide crucial ecosystem services for society \citep{lewis2015dominance}. The benefits provided by forests depend on ecological and physiological processes such as photosynthesis, respiration, hydraulic transport, nutrient cycling, growth, and mortality \citep{malhi2012,mcdowell2018,cusack2016}. These processes are strongly regulated by climatic and environmental conditions, which affect the availability of water, energy, and nutrients to plants \citep{nemani2003,wright2019}. Because the recovery of a forest from disturbance also depends on many of these physiological processes, environmental conditions may strongly influence how quickly forests recover and could explain an important part of changes in recovery, although disturbance type and history, and other evolutionary and ecological factors can also contribute \citep{poorter2016biomass,cole2014recovery}.

The rate at which forests recover from perturbations provides a quantitative measure of their dynamical stability, commonly termed engineering resilience \citep{Holling1996}. Recovery can become progressively slower as a dynamical system approaches a critical transition, a phenomenon known as critical slowing down (CSD) \citep{scheffer2009earlywarning} in dynamical systems theory. Because slower recovery causes the effects of perturbations to persist for longer, it changes the statistical properties of a system's time series. This can be measured by so-called CSD indicators, with the temporal autocorrelation and the variance being the most widely used indicators. Under appropriate assumptions, CSD thus allows the recovery rate to be inferred indirectly from natural fluctuations rather than measured from a limited sample of individual recovery events \citep{dakos2008slowing,scheffer2009earlywarning,smith2022empirical,boers2025}. This theoretical relationship has motivated the widespread use of CSD indicators to assess tropical forest resilience from satellite vegetation records \citep{verbesselt2016remotely,boulton2022pronounced,forzieri2022emerging}. However, inferring recovery from these indicators relies on assumptions about both the local system dynamics and the stochastic forcing that generates vegetation fluctuations. Changing mean environmental conditions can alter the forest state and its recovery dynamics, while changes in the magnitude or temporal persistence of environmental variability can alter autocorrelation and variance independently of vegetation recovery rates. CSD indicators can thus reflect changes in recovery dynamics, environmental forcing, or both \citep{dakos2015resilience,boers2021,boettner2022critical,morr2024a}; direct empirical comparisons have often found CSD indicators to be only weakly to moderately correlated with observed recovery rates \citep{smith2022empirical,smith2023reliability}, with limitations expected because remotely sensed vegetation records often do not satisfy the assumptions required for interpreting these indicators as proxies for recovery and, hence, resilience \citep{blaschke2025bridging,liu2026gaps}. 

Advanced CSD-based resilience metrics estimate recovery rate directly through regression or spectral methods, make substantially weaker assumptions about the driving noise, and can accommodate non-stationary correlated noise \citep{boers2021,morr2024a,morr2024b,boers2025}. Their application to real-world vegetation remains constrained mainly by the assumption that the system is close to equilibrium. Relating environmental conditions directly to observed post-disturbance recovery rates therefore offers a complementary, data-driven approach to quantify potential forest resilience changes and test whether environmental controls predict recovery better than CSD indicators computed from remotely sensed vegetation records.

For quantifying resilience, understanding the ecological and physiological properties represented by each vegetation product is key, especially when remotely sensed data are used. Tropical forests are functionally and structurally diverse ecosystems, reflecting the many ecosystem and physiological processes that maintain them under heterogeneous environmental conditions \citep{aguirregutierrez2025canopy}. Recovery may therefore differ among the properties represented by different vegetation products. Earth observation datasets provide complementary measures of these properties from sensors across optical and microwave wavelengths. Canopy greenness can be observed through the normalized difference vegetation index (NDVI), which reflects variation in leaf area and chlorophyll content and has multi-decadal records through products such as PKU GIMMS (derived from AVHRR) and MODIS \citep{li2023pkugimms,didan2021mod13c2}. Photosynthetic activity can be characterized using contiguous solar-induced chlorophyll fluorescence (CSIF), a spatially continuous estimate of fluorescence linked to photosynthesis \citep{zhang2018csif}, and the VODCA2GPP product which estimates gross primary production from passive-microwave vegetation optical depth (VOD) and temperature \citep{wild2022vodca2gpp}, hereafter GPP (VODCA). Microwave VOD also provides information on vegetation water content and canopy structure; CXKu-VOD, the merged C-, X- and Ku-band VOD from VODCA v2 \citep{zotta2024vodca}, is particularly sensitive to water-content dynamics in the upper canopy, whereas longer wavelength L-band VOD is sensitive to the whole vegetation layer, including woody components, and correlates with aboveground biomass \citep{rodriguezfernandez2018lvod,skulovich2024lvod}. These records therefore capture complementary dimensions of forest greenness, photosynthetic function, water status, and structure, which may exhibit different recovery dynamics and different responses to changing environmental conditions.

Forest inventories and satellite observations have already shown that leaf area, productivity, mortality and woody carbon stocks can respond differently to environmental change \citep{brienen2015longterm,hubau2020asynchronous,sullivan2020longterm,zhu2016greening,piao2020characteristics}. Studies of recovery after drought, mortality and succession likewise show that greenness and plant functioning can recover more quickly than canopy water and woody biomass \citep{dou2024satellite,poorter2021multidimensional,yan2025recovery}. It remains unclear whether environmental change produces a corresponding divergence in the post-disturbance recovery rate itself across humid tropical forests.

Here we ask (1) whether environmental conditions predict empirical forest recovery rates and how these predictions compare with CSD indicators computed from the vegetation time series themselves, (2) whether trends in recovery rates differ among vegetation properties, and (3) how these trends relate to warming and atmospheric drying. We train separate random forest models for each of six satellite vegetation products (NDVI (GIMMS), NDVI (MODIS), CSIF, GPP (VODCA), CXKu-VOD, and L-VOD) across humid tropical forests from 20° S to 20° N over 1989-2023, using climate, terrain, soil and vegetation characteristics (Table S3) to predict empirical recovery rates (\(\lambda_{\mathrm{emp}}\), obtained from exponential fits to post-disturbance recovery curves of the vegetation time series) and comparing spatially held-out predictions with CSD indicators (Fig. 1). A crucial advantage of our approach is that, unlike CSD-based metrics, it can be applied to multi-instrument satellite products such as VODCA, PKU GIMMS or AVHRR without the bias that affects CSD indicators \citep{smith2023reliability,smith2023reliability2}. This substantially increases the number and temporal duration of vegetation products that can be used for resilience estimation.

\begin{figure}[htbp]
\centering
\includegraphics[width=\linewidth,height=0.66\textheight,keepaspectratio]{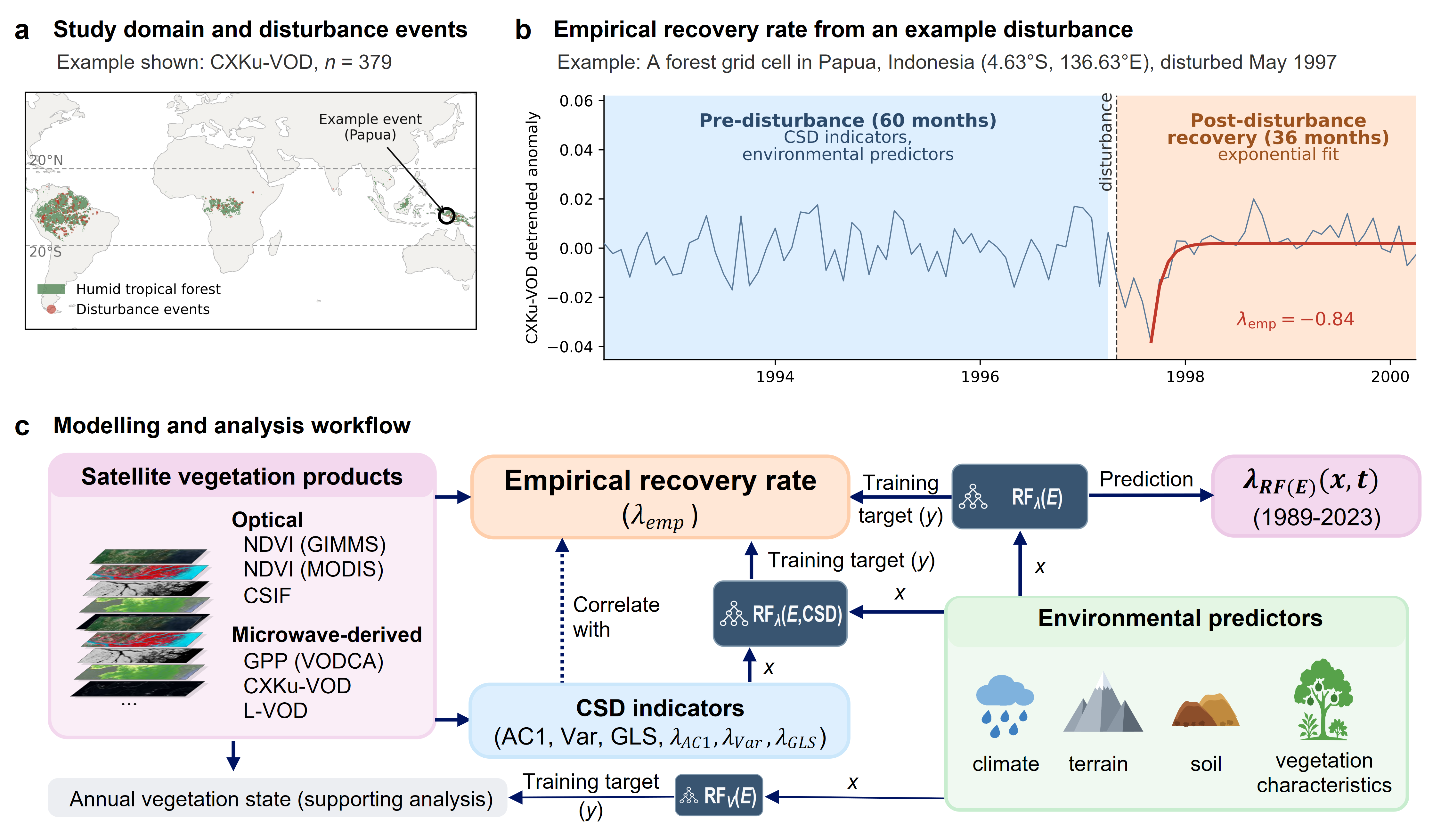}
\caption*{\textbf{Figure 1 | Environmental and critical slowing down models of tropical vegetation state and recovery.} \textbf{(a)} Humid tropical forest study domain from \(20^\circ\mathrm{S}\) to \(20^\circ\mathrm{N}\), showing disturbance events for CXKu-VOD (\(n=379\)) and the location of the example event in Papua, Indonesia. \textbf{(b)} Detrended CXKu-VOD anomaly before and after the disturbance detected in May 1997 at the example forest grid cell. Critical slowing down (CSD) indicators use the 60 months preceding the disturbance, and environmental predictors use the corresponding pre-disturbance period. The red line is the exponential fit to the 36 months after the disturbance, which provides the empirical recovery rate \(\lambda_{\mathrm{emp}}\); more negative recovery rates indicate faster recovery. \textbf{(c)} Modelling and analysis workflow for the optical products NDVI (GIMMS), NDVI (MODIS) and CSIF, and the microwave-derived products GPP (VODCA), CXKu-VOD and L-VOD. The environmental recovery model \(\mathrm{RF}_{\lambda}(E)\) predicts \(\lambda_{\mathrm{emp}}\) from climate, terrain, soil and vegetation characteristics (\(E\)), producing annual predicted recovery rates \(\lambda_{\mathrm{RF}(E)}(x,t)\) for 1989-2023. We evaluate the random forest model combining environmental and CSD predictors, \(\mathrm{RF}_{\lambda}(E,\mathrm{CSD})\), against the same empirical target. We also directly correlate individual CSD indicators with \(\lambda_{\mathrm{emp}}\). The vegetation state model \(\mathrm{RF}_{V}(E)\) predicts annual vegetation state as a supporting target. Prediction skill is evaluated using 15-fold spatial block cross-validation, with \(0.5^\circ\) blocks held out from model fitting.}
\end{figure}

\section{Results}

\subsection{Prediction of vegetation state and recovery}

To test whether the environmental predictors capture the spatial and temporal variation in each vegetation product before we use them to predict resilience, we first predict the annual vegetation state from environmental variables with a random forest model, \(\mathrm{RF}_{V}(E)\), separately for each of the six satellite vegetation products. We define vegetation state as the annual mean value of each vegetation product. Throughout our study, grid cells that have been exposed to human land use are excluded from the analysis (see Methods). The environmental predictors include climate variables in three temporal forms (long-term, four-year average before each reference year, and one year before each reference year), together with physiographic, soil and forest characteristics (Table S3). The predicted and observed vegetation states are strongly correlated under 15-fold spatial block cross-validation, with complete \(0.5^\circ\) blocks held out from model training, for all six products (Pearson's \textit{r} = 0.65-0.87; Table 1; Fig. 2), using a sample of 25,000 annual grid-cell observations per product. Environmental conditions therefore capture substantial variation in the observed state of each vegetation product.

\begin{table}[htbp]
\centering
\caption*{\textbf{Table 1 | Prediction skill for vegetation state and empirical recovery rate.} For vegetation state as the target, \(r\) is the Pearson correlation between observed annual product values and out-of-fold predictions from the vegetation state model \(\mathrm{RF}_{V}(E)\) under 15-fold spatial block cross-validation using \(0.5^\circ\) blocks, based on 25,000 annual grid-cell observations per product. For recovery rate as the target, \(r\) is the Pearson correlation between empirical post-disturbance recovery rate \(\lambda_{\mathrm{emp}}\) and (i) out-of-fold predictions from the environmental recovery model \(\mathrm{RF}_{\lambda}(E)\), i.e. \(\lambda_{\mathrm{RF}(E)}\), (ii) the CSD indicator which shows the highest spatial correlation with \(\lambda_{\mathrm{emp}}\) among those with the theoretically expected positive sign, and (iii) predictions from the combined environmental and CSD model \(\mathrm{RF}_{\lambda}(E,\mathrm{CSD})\). \(n\) is the number of disturbance events in each comparison. \(n\) differs among comparisons because the recovery-rate forms of AC1 and GLS are undefined for some events; \(\mathrm{RF}_{\lambda}(E,\mathrm{CSD})\) uses only events for which all six CSD indicators are defined. Theory expects each CSD indicator to increase as recovery slows, so the expected sign of its correlation with \(\lambda_{\mathrm{emp}}\) is positive. More negative \(\lambda_{\mathrm{emp}}\) denotes faster recovery. AC1 denotes lag-one autocorrelation, Var denotes variance and GLS denotes a generalized least-squares estimate of recovery rate \citep{boers2021}; \(\lambda_{\mathrm{AC1}}\), \(\lambda_{\mathrm{Var}}\) and \(\lambda_{\mathrm{GLS}}\) are the corresponding recovery-rate estimates. Significance symbols use two-sided \(t\) tests of \(r\), with \texttt{**} for \(p<0.01\) and \texttt{*} for \(p<0.05\). Bold marks the higher \(\mathrm{RF}_{\lambda}\) \(r\) in each row.
Additional model configurations and residual spatial diagnostics are reported in Table S1. Across all six products, \(\lambda_{\mathrm{RF}(E)}\) is more strongly correlated with the empirical recovery rate \(\lambda_{\mathrm{emp}}\) than the best individual CSD indicator, while adding CSD indicators provides little additional prediction skill.}
\linespread{1}\selectfont
\begin{tabular}{>{\raggedright\arraybackslash}p{2.4cm} >{\centering\let\newline\\\arraybackslash}p{2.8cm} >{\centering\let\newline\\\arraybackslash}p{2.8cm} >{\centering\let\newline\\\arraybackslash}p{3.0cm} >{\centering\let\newline\\\arraybackslash}p{2.8cm}}
\toprule
 & \textbf{Vegetation state} & \multicolumn{3}{c}{\textbf{Recovery rate, $\lambda_{\mathrm{emp}}$}} \\
\cmidrule(lr){2-2}\cmidrule(lr){3-5}
\textbf{Product} & \textbf{Random forest\newline {\boldmath$\mathrm{RF}_{V}(E)$} $r$} & \textbf{Random forest\newline {\boldmath$\mathrm{RF}_{\lambda}(E)$} $r$ ($n$)} & \textbf{Best CSD indicator $r$ ($n$)} & \textbf{Random forest\newline {\boldmath$\mathrm{RF}_{\lambda}(E,\mathrm{CSD})$} $r$ ($n$)} \\
\midrule
NDVI (GIMMS) & 0.87** & \textbf{0.31**} (1004) & 0.12** (808)\newline \ensuremath{\lambda_{\mathrm{GLS}}} & 0.29** (795) \\
NDVI (MODIS) & 0.86** & \textbf{0.44**} (786) & 0.02 (625)\newline \ensuremath{\lambda_{\mathrm{GLS}}} & 0.36** (615) \\
CSIF & 0.85** & \textbf{0.46**} (309) & 0.10 (299)\newline \ensuremath{\lambda_{\mathrm{AC1}}} & 0.43** (299) \\
\midrule
GPP (VODCA) & 0.65** & \textbf{0.61**} (906) & 0.13** (906)\newline Var & \textbf{0.61**} (794) \\
CXKu-VOD & 0.81** & \textbf{0.44**} (379) & 0.33** (379)\newline AC1 & 0.39** (335) \\
L-VOD & 0.85** & 0.29** (642) & 0.18** (642)\newline AC1 & \textbf{0.30**} (584) \\
\bottomrule
\end{tabular}
\end{table}

\begin{figure}[htbp]
\centering
\includegraphics[width=\linewidth,height=0.66\textheight,keepaspectratio]{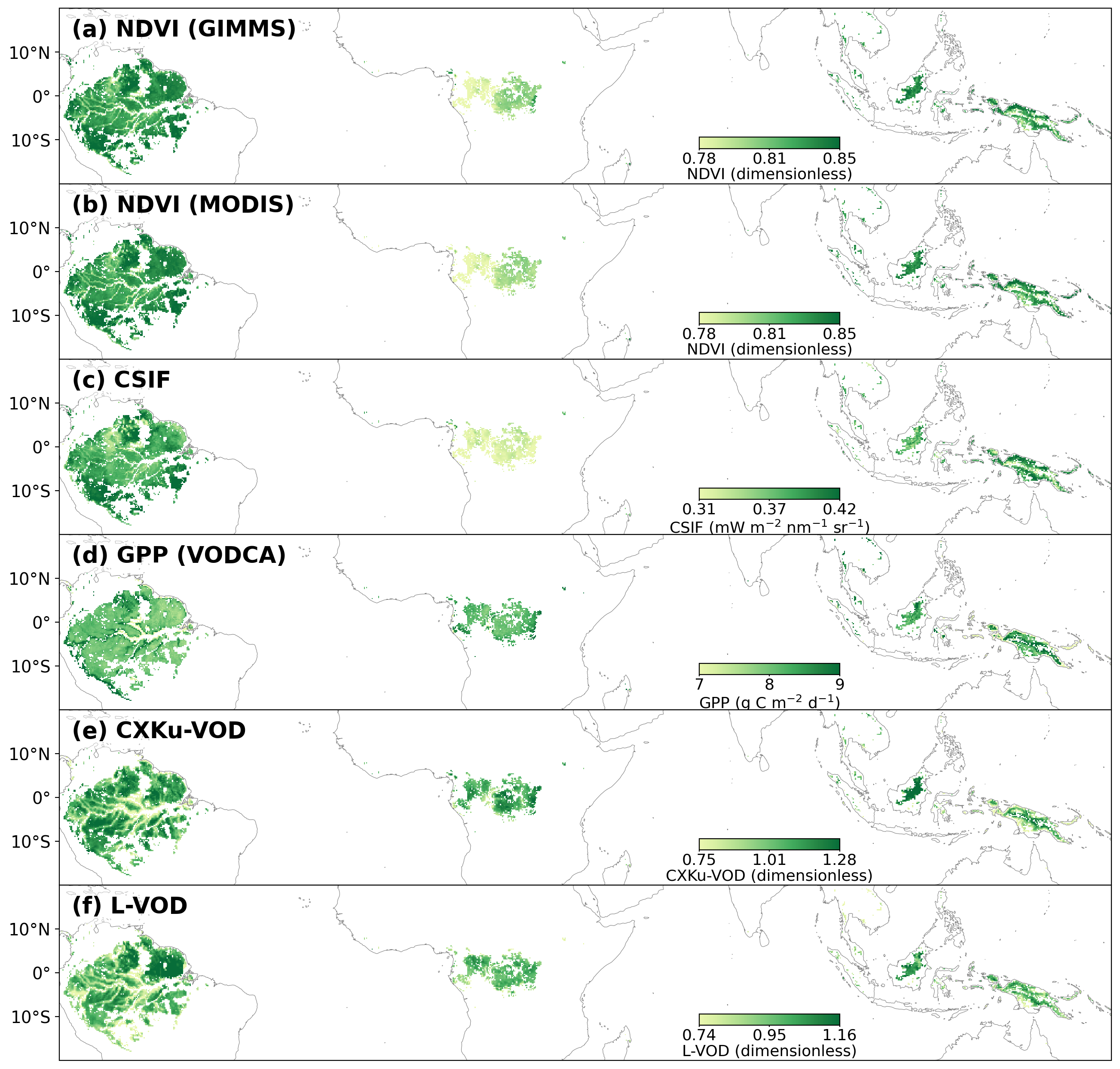}
\caption*{\textbf{Figure 2 | Annual vegetation state predicted from environmental variables across six vegetation products.} Maps show annual vegetation state predicted from environmental variables and averaged over 1989-2023 for \textbf{(a)} NDVI (GIMMS), \textbf{(b)} NDVI (MODIS), \textbf{(c)} CSIF, \textbf{(d)} GPP (VODCA), \textbf{(e)} CXKu-VOD and \textbf{(f)} L-VOD. Values are shown in each product's native units on product-specific scales using a Plate Carrée projection. Out-of-fold Pearson correlations under spatial block cross-validation range from \(r=0.65\) to \(0.87\), based on 25,000 annual grid-cell observations per product; per product values are shown in Table 1.}
\end{figure}

We next test whether environmental conditions can predict forest resilience, which we quantify as the rate of recovery after disturbance in the different vegetation products. The empirical recovery rate \(\lambda_{\mathrm{emp}}\) is estimated from the 36 months following each detected disturbance (see Methods). We train a separate random forest model, \(\mathrm{RF}_{\lambda}(E)\), for each product to predict \(\lambda_{\mathrm{emp}}\) from the same environmental predictors as \(\mathrm{RF}_{V}(E)\); these predictors are either long-term or from the pre-disturbance period, with no information from the post-disturbance recovery years included. Across 309-1,004 disturbance events per product, out-of-fold predictions from \(\mathrm{RF}_{\lambda}(E)\), denoted \(\lambda_{\mathrm{RF}(E)}\), correlate with \(\lambda_{\mathrm{emp}}\) at Pearson's \textit{r} = 0.29-0.61 (Table 1). These full environmental models \(\mathrm{RF}_{\lambda}(E)\) are then compared, on the same events and spatial folds, with models using only static predictors and long-term climatology (Table S1), showing that environmental conditions in the years before each disturbance improve recovery prediction beyond the long-term climatology and static site properties. Because \(\mathrm{RF}_{\lambda}(E)\) is trained on disturbance events but applied annually across the study domain, we also verify that the environmental predictor variables used for annual prediction remain within the ranges represented in the training data across nearly all forest grid cells, so the annual predictions require little extrapolation (Fig. S1); the spatial block cross-validation design and additional model diagnostics are reported in Fig. S3 and Table S1.

For comparison, we calculate six CSD indicators: lag-one autocorrelation (AC1), variance (Var), a generalized least-squares restoring rate estimate (GLS), and their recovery rate-mapped forms (\(\lambda_{\mathrm{AC1}}\), \(\lambda_{\mathrm{Var}}\) and \(\lambda_{\mathrm{GLS}}\); see Methods for details) from the 60 months before each disturbance. The best individual CSD indicator for each product correlates weakly with \(\lambda_{\mathrm{emp}}\) at Pearson's \textit{r} = 0.02-0.33, underperforming \(\lambda_{\mathrm{RF}(E)}\) for every product (Table 1; Table S2a). When each indicator is instead calculated over the whole record, which includes the disturbance and the recovery from which \(\lambda_{\mathrm{emp}}\) is estimated, the best indicator correlations rise to \textit{r} = 0.14-0.42 but still remain below those of \(\lambda_{\mathrm{RF}(E)}\) for every product (Table S2b). Adding the six CSD indicators to the environmental predictors provides little additional predictive skill, indicating that the CSD indicators contribute little predictive information beyond the environmental variables. Environment-based resilience estimates are therefore better predictors of empirical post-disturbance recovery rates in tropical forests than the CSD indicators tested here.

\subsection{Spatial patterns and product agreement}

Predicted recovery-rate trends are spatially heterogeneous across the humid tropics and differ among the six vegetation products (Fig. 3). For each product, we apply \(\mathrm{RF}_{\lambda}(E)\) to the static and long-term predictors together with the four-year average and preceding-year predictor forms for each year, producing annual \(\lambda_{\mathrm{RF}(E)}\) predictions over 1989-2023; the Theil-Sen slope is fitted at each grid cell to seven non-overlapping 5-year means of these predictions. Resilience increase occurs across 60-83\% of forest grid cells in the three optical products. In the microwave-derived products, resilience increase occurs in 68\% of grid cells for GPP (VODCA), 15\% for CXKu-VOD and 40\% for L-VOD. Trends towards faster predicted recovery, and thus increasing resilience, predominate in all three optical products and GPP (VODCA), whereas CXKu-VOD and L-VOD are dominated by trends towards lower resilience. An independently estimated, CSD-based recovery rate (\(\lambda_{\mathrm{GLS}}\)), calculated directly from each product's time series rather than predicted from environmental conditions, shows the same predominance of slower-recovery trends in all three microwave-derived products, though with less agreement among the optical products (Fig. S5).

\begin{figure}[htbp]
\centering
\includegraphics[width=\linewidth,height=0.66\textheight,keepaspectratio]{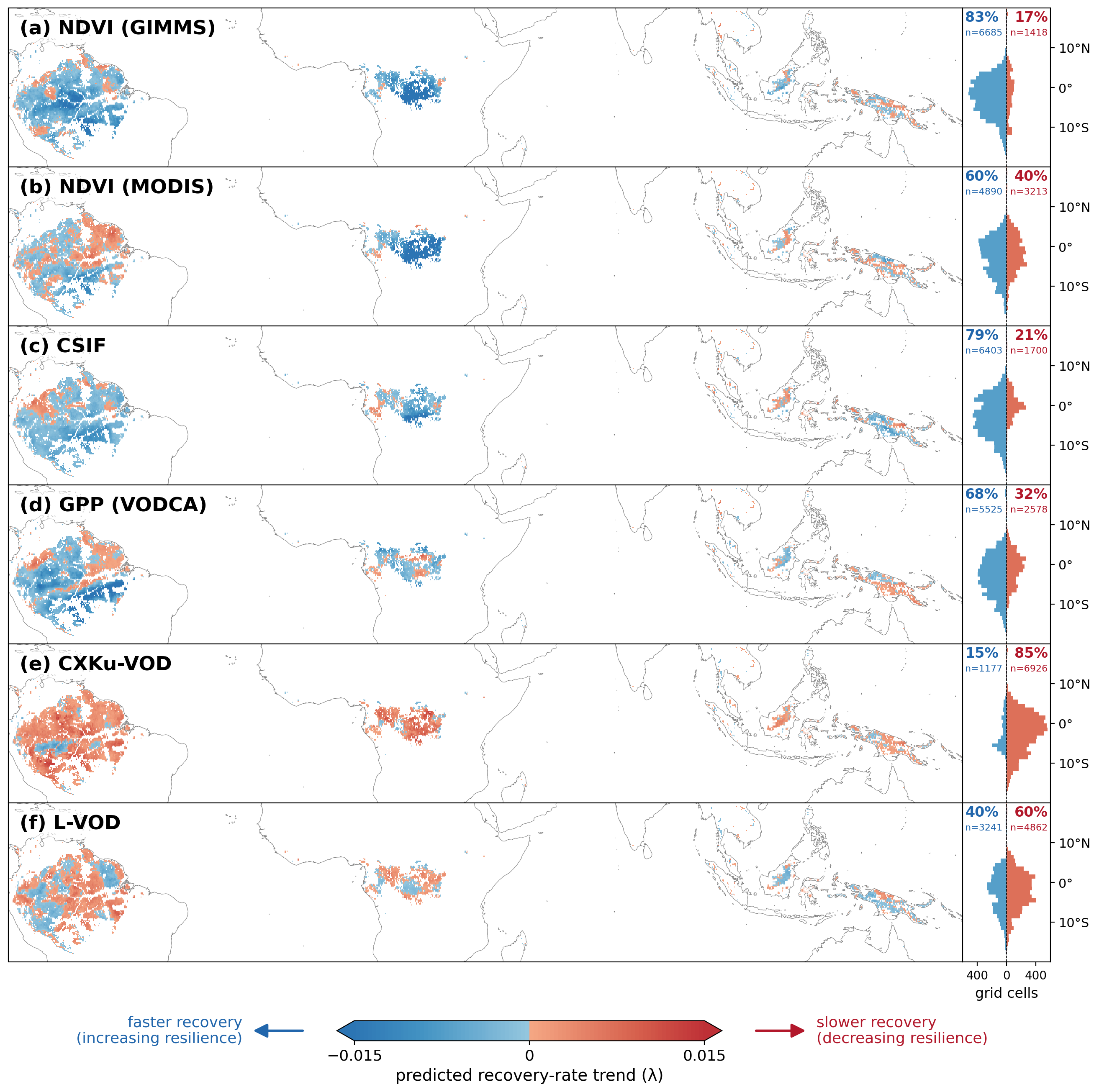}
\caption*{\textbf{Figure 3 | Spatial patterns of change in predicted tropical forest recovery rate.} Panels \textbf{(a-f)} show predicted recovery-rate trends for NDVI (GIMMS), NDVI (MODIS), CSIF, GPP (VODCA), CXKu-VOD and L-VOD across the 8,103 forest grid cells represented by all six products. At each grid cell, the trend is the Theil-Sen slope fitted to non-overlapping 5-year window means of the annual predicted recovery rate \(\lambda_{\mathrm{RF}(E)}\) over 1989-2023. Negative trends in blue indicate increasingly faster recovery, whereas positive trends in red indicate increasingly slower recovery. The distributions at the right give the numbers of grid cells with negative and positive trends by latitude; percentages and \(n\) give their pantropical shares and counts. Negative trends representing faster recovery predominate in all three optical products (60-83\% of grid cells), whereas two of the three microwave-derived products show predominantly positive trends representing slower recovery.}
\end{figure}

Direct comparison of the six products shows that their spatial agreement depends on the specific quantity being compared (Fig. 4). We compare predicted vegetation state averaged over 1989-2023, mean predicted recovery rate and predicted recovery-rate trend across the 8,103 grid cells represented by all six products, standardizing each field before calculating pairwise Pearson correlations. Vegetation state is highly similar among the optical products, with a mean Pearson correlation of \(r=0.85\), compared with \(r=0.32\) among the microwave-derived products and \(r=0.14\) between optical and microwave-derived products. Agreement is weaker for predicted recovery-rate trends, but remains greater among the optical products (\(r=0.59\)) than among the microwave-derived products (\(r=-0.04\)) or between groups (\(r=-0.06\)); the two NDVI products show the strongest pairwise agreement in trend patterns (\(r=0.66\)). Mean predicted recovery rates show a different pattern (Fig. S8), with mean correlations of \(r=0.31\) among the optical products, \(r=0.10\) among the microwave-derived products and \(r=0.12\) between groups.

\begin{figure}[htbp]
\centering
\includegraphics[width=\linewidth,height=0.66\textheight,keepaspectratio]{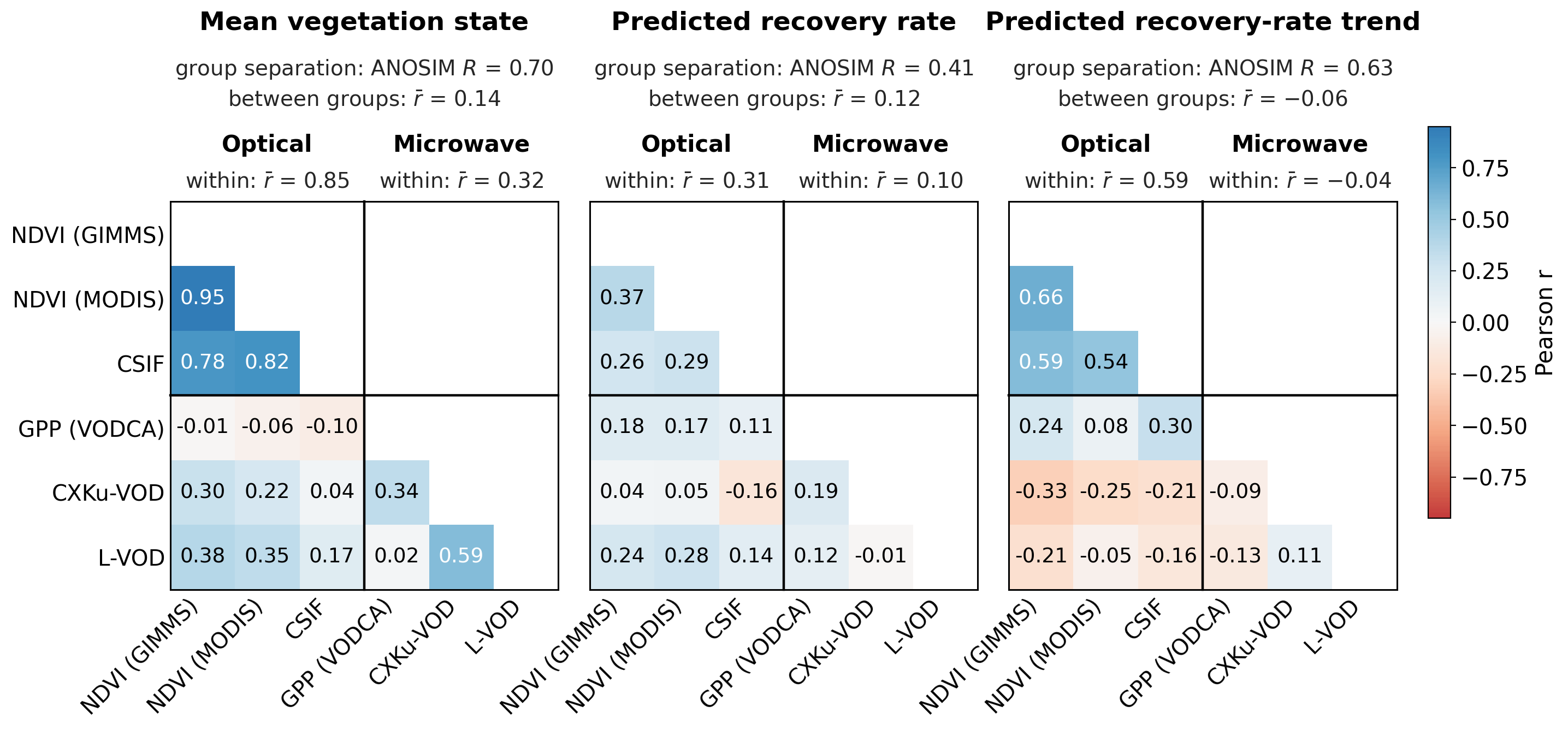}
\caption*{\textbf{Figure 4 | Pairwise agreement among vegetation products in predicted vegetation state and recovery rate.} Heatmap cells show Pearson correlations (\(r\)) between standardized spatial fields across the 8,103 forest grid cells represented by all six products. The three matrices compare predicted vegetation state averaged over 1989-2023, mean predicted recovery rate \(\lambda_{\mathrm{RF}(E)}\), and the Theil-Sen trend in \(\lambda_{\mathrm{RF}(E)}\) calculated from non-overlapping 5-year window means over 1989-2023. Positive \(r\) indicates similar spatial patterns, whereas negative \(r\) indicates opposing spatial patterns. Mean pairwise correlations are shown within the optical products, within the microwave-derived products and between groups. Analysis of similarities (ANOSIM), using \(1-r\) as the pairwise dissimilarity, gives \(R=0.70\), \(0.41\) and \(0.63\) for vegetation state, mean predicted recovery rate and predicted recovery-rate trend, respectively. All exact permutation \(p\) values are \(0.10\), the smallest attainable value among the ten balanced partitions of three products per group. Agreement is strongest among optical products for vegetation state and predicted recovery-rate trends.}
\end{figure}

The optical and microwave-derived product groups separate more clearly in vegetation state and predicted recovery-rate trends than in mean predicted recovery rate. Analysis of similarities (ANOSIM) gives \(R=0.70\) for vegetation state and \(R=0.63\) for predicted recovery-rate trend, compared with \(R=0.41\) for mean predicted recovery rate (Fig. 4; Fig. S4). The corresponding exact permutation \(p\) value is 0.10 for all three quantities; this is the smallest attainable value with three products per group. Thus, the optical and microwave-derived product groups differ most clearly in their spatial patterns of vegetation state and in where resilience is changing, rather than in their mean predicted recovery rates. Grouping NDVI (GIMMS), NDVI (MODIS), CSIF and GPP (VODCA) against CXKu-VOD and L-VOD separates the predicted recovery-rate trends completely (\(R=1.00\), \(p=0.067\), the smallest attainable value for groups of four and two products).

\subsection{Environmental associations across optical and microwave-derived products}

For each product, we assess environmental associations by calculating Pearson correlations across the 8,103 grid cells between predicted recovery-rate trends and the corresponding environmental trends (Fig. 5). Greater warming and atmospheric drying are generally associated with trends towards faster predicted recovery in the three optical products and GPP (VODCA), but towards slower predicted recovery in CXKu-VOD and L-VOD (Fig. 5). Annual precipitation and mean soil moisture show the opposite associations. Across the study domain, annual mean temperature, mean diurnal temperature range, potential evapotranspiration (PET), vapor pressure deficit (VPD) and both climatic water deficit (CWD) variables increase across most of the forested grid cells, whereas annual precipitation and mean soil moisture decrease.

When the products are grouped by sensor type (the three optical and three microwave-derived products), the mean correlations also differ between these two groups for eight climate indices (Table S5). The microwave-derived mean minus the optical mean is positive for all six temperature, PET, VPD and CWD indices, ranging from \(+0.52\) for annual mean temperature to \(+0.70\) for CWD during the driest quarter, and negative for the remaining two, annual precipitation (\(-0.51\)) and mean soil moisture (\(-0.39\)). These indices, selected from the list shown in Fig. 5, are the annual mean or total of each of the six variables (the first row of each group in Fig. 5), the mean diurnal temperature range (the most important temperature variable in four of the six recovery-rate models; Table S4) and the CWD of the driest quarter (the dry-season counterpart of annual total CWD; see Methods). Although GPP (VODCA) estimates gross primary production from microwave VOD (and temperature), its correlations with environmental variables resemble those of the optical products rather than those of the other two microwave-derived products. Removing GPP (VODCA) increases the absolute difference between the two group means for every variable. More generally, excluding any product in turn preserves the sign of the difference between group means for the environmental variables, with 95\% spatial-block bootstrap intervals excluding zero with both \(5^\circ\) and \(10^\circ\) bootstrap blocks (Table S5). The difference between the two groups therefore does not depend on any single product and remains distinguishable from zero after accounting for spatial dependence. Comparing CXKu-VOD and L-VOD with the other four products gives the same signs, with all intervals again excluding zero. When each of the temperature, VPD, precipitation and soil moisture trends is controlled for the other three, the partial correlations still show the difference between the groups for temperature, VPD and precipitation. This is most clearly visible for VPD (Fig. S6). 

To test which climate predictor trends the predicted recovery-rate trends depend on, we remove the 1989-2023 trends from groups of predictors in the fitted environmental recovery models \(\mathrm{RF}_{\lambda}(E)\) (Table S6). Removing the trends from all climate predictors reduces each product's predicted recovery-rate trend by 93-114\% (a reduction above 100\% leaves a weak trend of the opposite sign), whereas removing them from only the temperature or only the precipitation predictors reduces the trend less for most products, by 7-58\% and 6-43\%, respectively; the trend instead strengthens for NDVI (MODIS) when only the temperature trends are removed and for L-VOD when only the precipitation trends are removed. Removing only the temperature trends weakens NDVI (GIMMS), CSIF and GPP (VODCA) trends towards faster recovery and the CXKu-VOD trend towards slower recovery, and more than offsets the L-VOD trend towards slower recovery. Removing only the precipitation trends changes the predicted trends more than removing only the temperature trends for NDVI (GIMMS), NDVI (MODIS) and GPP (VODCA), whereas the reverse holds for CSIF, CXKu-VOD and L-VOD (Table S6). Although most of the CXKu-VOD trend is removed only when all climate predictors are detrended, the CXKu-VOD and L-VOD trends towards slower recovery in the fitted models are linked more to the temperature trends than to the precipitation trends.

\begin{figure}[htbp]
\centering
\includegraphics[width=\linewidth,height=0.78\textheight,keepaspectratio]{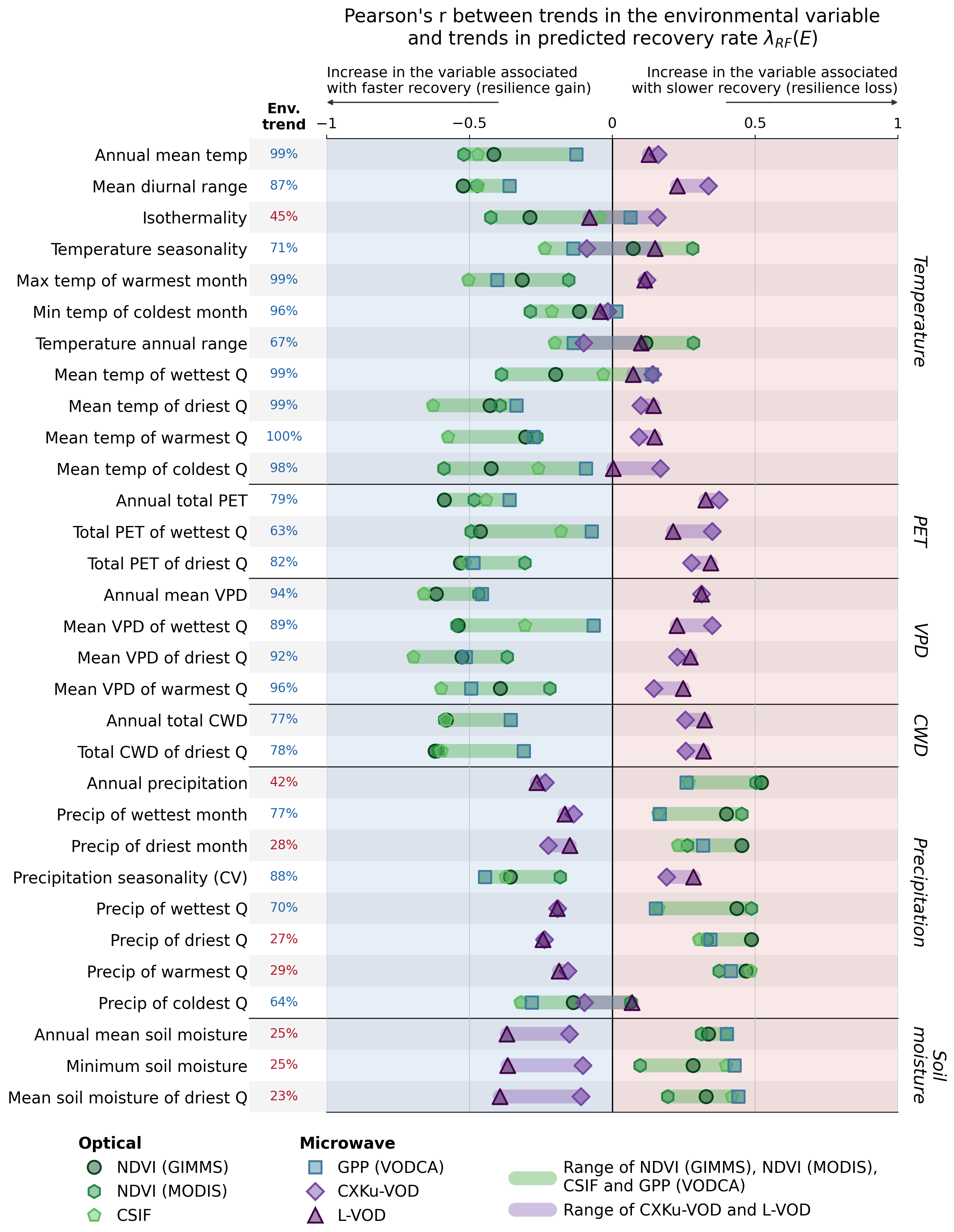}
\captionsetup{font={small,stretch=1}}
\caption*{\textbf{Figure 5 | Environmental associations with predicted recovery-rate trends across vegetation products.} Markers show Pearson correlations (\(r\)) across 8,103 forest grid cells between Theil-Sen trends in predicted recovery rate \(\lambda_{\mathrm{RF}(E)}\) and the corresponding environmental trends, calculated from non-overlapping 5-year window means over 1989-2023. Marker shapes and colours distinguish NDVI (GIMMS), NDVI (MODIS), CSIF, GPP (VODCA), CXKu-VOD and L-VOD. Rows are grouped by temperature, potential evapotranspiration (PET), vapor pressure deficit (VPD), climatic water deficit (CWD), precipitation and soil moisture; Q denotes quarter (three-month period). The leftmost column (Env. trend) gives the percentage of grid cells in which each environmental variable increased over the same period. Positive \(r\) means that an increase in the variable is associated with slower predicted recovery; negative \(r\) with faster predicted recovery. Variables related to warming and atmospheric drying generally show negative correlations for the optical products and mostly positive correlations for the microwave-derived products, while precipitation and soil moisture show the opposite pattern.}
\end{figure}

To simulate possible future changes in resilience, we apply \(\mathrm{RF}_{\lambda}(E)\) to a counterfactual climate that represents \(2\,^\circ\mathrm{C}\) of global mean warming above pre-industrial conditions (Fig. 6). This counterfactual climate comes from the TerraClimate \(+2\,^\circ\mathrm{C}\) product, which adjusts each monthly value of the observed record with pattern-scaled CMIP6 changes. We recompute all climate predictors from these adjusted monthly fields and use them in place of the observed climate predictors (see Methods section \ref{sect:counterfactual}). Relative to observed climate, mean \(\lambda_{\mathrm{RF}(E)}\) over the full time series shifts towards faster predicted recovery for the optical products (\(\Delta=-0.087\) to \(-0.006\)) and GPP (VODCA) (\(\Delta=-0.007\)), but towards slower predicted recovery for CXKu-VOD and L-VOD (\(\Delta=+0.019\) to \(+0.043\)). These shifts have the same sign as the observed recovery-rate trends over 1989-2023 for all six products. However, changes are very small for NDVI (MODIS) and GPP (VODCA). Removing the 1989-2023 trend in the precipitation predictors weakens the predicted recovery-rate trends of NDVI (MODIS) and GPP (VODCA) by 36\% and 43\%, respectively, whereas removing the temperature trend strengthens the NDVI (MODIS) trend by 2\% and weakens the GPP (VODCA) trend by 16\% (Table S6). Setting only the temperature predictors to their \(+2\,^\circ\mathrm{C}\) values shifts mean \(\lambda_{\mathrm{RF}(E)}\) towards faster recovery for both products (\(\Delta=-0.016\) and \(-0.015\)), but the other climatic changes in the scenario partly offset these shifts. In the fitted models, NDVI (MODIS) and GPP (VODCA) trends towards faster recovery are linked more to the precipitation trends than to the temperature trends, and their small net shifts under \(+2\,^\circ\mathrm{C}\) reflect this partial offset rather than an absence of response to warming. Together, the experiments show that, in the fitted models, historical recovery-rate trends depend on the climate predictor trends taken together, with the relative weight of temperature and precipitation differing by product. Under \(+2\,^\circ\mathrm{C}\), the temperature predictors alone shift recovery towards faster rates in the optical products and GPP (VODCA) and towards slower rates in CXKu-VOD and L-VOD, so the temperature predictors set the direction of the divergence between products; the remaining climate changes enlarge or partly offset these shifts (Table S6). Both the correlations and counterfactual predictions characterize the environmental dependence represented by the fitted models. Under observed and counterfactual conditions, the median share of selected predictor values within the ranges represented in the training data is at least 98.89\% for every product, and at least 98.93\% of cells have coverage of at least 80\% (Figs. S1 and S2).

\begin{figure}[htbp]
\centering
\includegraphics[width=\linewidth,height=0.66\textheight,keepaspectratio]{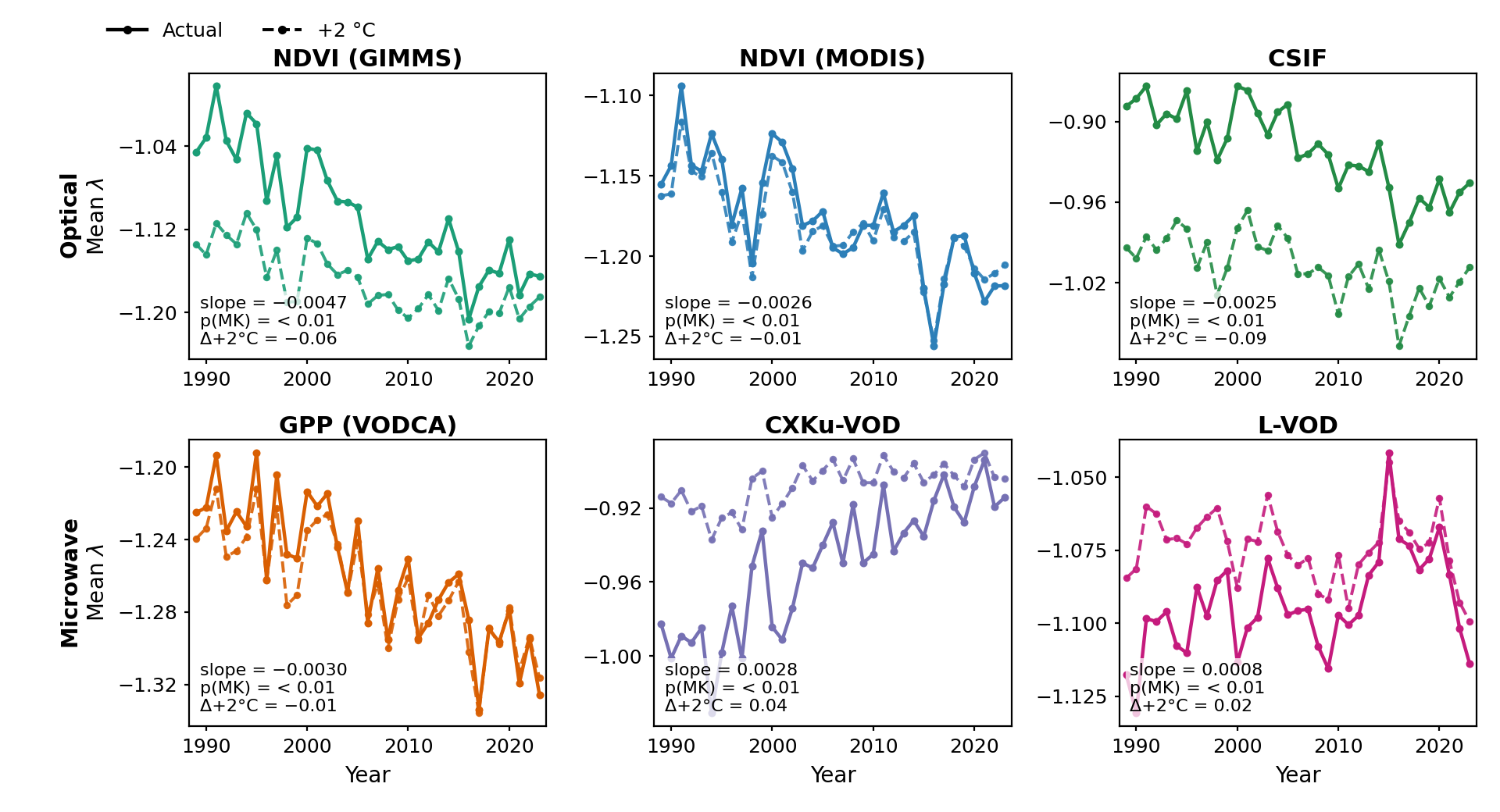}
\caption*{\textbf{Figure 6 | Predicted recovery under observed and \(+2\,^\circ\mathrm{C}\) climate.} Panels show the annual spatial mean predicted recovery rate \(\lambda_{\mathrm{RF}(E)}\) for the optical products NDVI (GIMMS), NDVI (MODIS) and CSIF in the top row and the microwave-derived products GPP (VODCA), CXKu-VOD and L-VOD in the bottom row. Solid lines show predictions under observed climate from 1989-2023. Dashed lines show predictions from the same fitted models and the same fixed set of grid cells after the climate predictors are recomputed from the TerraClimate \(+2\,^\circ\mathrm{C}\) monthly fields, which adjust the observed record of the same years by pattern-scaled CMIP6 changes in climatic means and interannual variability for \(2\,^\circ\mathrm{C}\) of global mean warming above pre-industrial conditions. More negative \(\lambda_{\mathrm{RF}(E)}\) indicates faster predicted recovery. Each inlay reports the Theil-Sen slope of the predictions under observed climate, its two-sided Mann-Kendall trend test \(p\) value, and \(\Delta+2\,^\circ\mathrm{C}\) is the period-mean shift under the counterfactual relative to observed climate. Negative \(\Delta+2\,^\circ\mathrm{C}\) indicates faster predicted recovery under the counterfactual. The shift is negative for all three optical products and GPP (VODCA), but positive for CXKu-VOD and L-VOD.}
\end{figure}

\section{Discussion}

Our results establish that environmental conditions provide a stronger empirical basis for estimating post-disturbance recovery than the CSD indicators tested here. The empirical recovery rate \(\lambda_{\mathrm{emp}}\) directly quantifies resilience, but suitable disturbance events are too sparse to resolve changes continuously across space and time. CSD indicators have been widely used to address this constraint by inferring recovery from ordinary vegetation fluctuations; variance and lag-one autocorrelation are theoretically related to the linear restoring rate and hence to empirical recovery \citep{boers2022,boers2025}. Empirical evaluation based on vegetation optical depth confirmed the theoretically expected relationships between CSD indicators and empirical post-disturbance recovery rates to some extent \citep{smith2022empirical}, but these relationships differ between vegetation products \citep{blaschke2025bridging}. Here, our results show that environmental conditions provide a consistently stronger link to empirical recovery and, thus, resilience, across the six vegetation products. Random forest models using event-resolved environmental conditions predict recovery better than the tested CSD indicators and outperform models using long-term climatology alone. The environmental recovery models also outperform the CSD indicators when each indicator is calculated over the whole record, as in Blaschke et al.\citep{blaschke2025bridging}, although the whole record includes the recovery from which \(\lambda_{\mathrm{emp}}\) is estimated (Table S2b). The whole-record CSD correlations are different from those reported by Blaschke et al.\citep{blaschke2025bridging}, mainly because the two studies assess records of different length and select disturbance events differently. The consistent advantage of the environmental recovery models over CSD indicators indicates that the environmental conditions contain important information about vegetation resilience that is not captured consistently by vegetation fluctuations alone. Predicting recovery from environmental conditions therefore provides a successful path to extend sparse empirical recovery observations across space and time. Compared with CSD indicators, our environmentally predicted recovery rates and, hence, resilience estimates, could also help interpret whether an apparent CSD-based warning signal coincides with environmental conditions that predict slower recovery.

Ecological studies show that different forest and tree properties recover on different timescales. For example, following a drought, leaves or photosynthetic activity can recover more quickly than upper-canopy and woody components, which depend on slower hydraulic and structural recovery \citep{dou2024satellite}. Likewise, longer-term studies of tropical forest succession show faster recovery of plant functioning than of biomass and other structural properties \citep{poorter2021multidimensional}. The satellite products used here broadly span these different properties. NDVI represents canopy greenness and CSIF photosynthetic activity, whereas microwave VOD responds to vegetation water across different canopy depths, with longer-wavelength L-VOD including greater contributions from woody components and correlating closely with biomass. GPP (VODCA) is an intermediate case, representing productivity but derived from microwave VOD together with temperature. Our results show that these broad differences in the properties represented by each dataset extend to their recovery dynamics. Predicted absolute recovery rates agree only weakly between the different vegetation products, and between the optical and microwave-derived groups. In contrast, the trends of recovery rates over time separate the two groups more clearly, with particularly large trend agreement among the optical products (Fig. 4; Fig. S4c; Fig. S8). A likely cause of this result is that maps of predicted absolute recovery rates result from the combined influence of static site-specific properties (for instance related to soil types) as well as climatic conditions (Table S4). Trend maps instead reflect changing climatic conditions at each site while static properties and long-term climatology remain fixed. 
Products can therefore share responses to climatic change without agreeing on the full spatial pattern of mean recovery; likewise, they can show similar absolute values and spatial patterns, while showing opposite trends over time. The temperature-only \(+2\,^\circ\mathrm{C}\) counterfactual illustrates the contrasting model responses: with the other predictors held at their observed values, the models predict faster recovery for the optical products and GPP (VODCA), but slower recovery for CXKu-VOD and L-VOD (Table S6). In the corresponding precipitation-only experiment, L-VOD also shifts towards faster recovery, indicating that the product separation depends on which climate predictors change (Table S6). Historical trends and the \(+2\,^\circ\mathrm{C}\) counterfactual responses, along with environmental associations, suggest that under warming and drying, the recovery of canopy greenness and photosynthesis separates from recovery of vegetation water content and aboveground biomass. This extends and complements previous evidence for faster recovery of leaf and functional properties than of water- and biomass-related properties \citep{dou2024satellite,poorter2021multidimensional,yan2025recovery}, by suggesting that the recovery rates of these properties can also respond differently to environmental change.

A crucial benefit of the approach introduced here is that the trained model only takes environmental data as input. These predictor variables are generally easier to interpret, less uncertain, and easier to predict across different timescales than remotely sensed vegetation products. These benefits allow the models to predict recovery for every forest grid cell and year from 1989 to 2023 and under the \(+2\,^\circ\mathrm{C}\) climate, provided that the relationship between environmental conditions and recovery learned from the disturbance events holds over time and under the warmer climate. The models learn this relationship from events that differ in both location and disturbance year, and for all six products, the predictors describing conditions in the years before each event improve out-of-fold prediction beyond models using long-term climatology alone (Table S1). Under both observed and \(+2\,^\circ\mathrm{C}\) climate, nearly all forest grid cells keep most of their predictor values within the ranges of the training events, so the predictions require little extrapolation (Figs. S1 and S2). Within the same \(5^\circ\) regions, the empirical recovery rates of later disturbance events differ from those of earlier events in the direction of the predicted trends, with faster recovery for the three optical products and GPP (VODCA) and slower recovery for CXKu-VOD and L-VOD (Fig. S9). Since these differences are larger than those predicted by our models the divergence between products is therefore already present in the empirical recovery rates, not only an artefact of the model predictions.

In line with the expected improvements, our empirical results indeed show that tropical forest resilience can be estimated more robustly from environmental conditions than from CSD metrics applied to satellite products. In addition to the strongly improved correlations to empirical recovery rates as a direct measure of resilience, resilience trends as estimated via our environmental recovery model also show much more coherent and interpretable spatial patterns than the typically rather noisy CSD-based trend patterns. 

In particular for the Amazon, we infer a coherent trend toward increasing environmentally-predicted resilience for NDVI (GIMMS), CSIF and GPP (VODCA), while we see overall decreasing resilience across almost the whole basin for CXKu-VOD and especially in the central parts of the Amazon for L-VOD (Fig. 3). NDVI (MODIS) is more mixed, with decreasing resilience across much of the north-eastern Amazon. African tropical forests show the same contrast between products, and both NDVI products indicate increasing resilience there more uniformly than in the Amazon. For tropical forests in Southeast Asia and New Guinea the results are more mixed, with L-VOD mostly showing increasing resilience, but spatial patterns are still substantially more coherent than for CSD-based analyses in the literature. Across the study domain, the fitted models link the trends towards decreasing resilience in CXKu-VOD and L-VOD more to the trends in the temperature predictors than to the precipitation predictors; the trends towards increasing resilience depend more on the precipitation predictors than on the temperature predictors for both NDVI products and GPP (VODCA), and more on the temperature predictors for CSIF (Table S6). 

Our results extend the established distinction between functional and structural forest responses to the post-disturbance recovery rate itself, showing that tropical forest resilience, measured as recovery rate, is diverging among vegetation properties under warming rather than declining uniformly. Detecting and interpreting this divergence is made possible by bringing together lines of evidence that are usually considered separately, and satellite monitoring of tropical forest resilience can therefore be strengthened by combining them. Empirical post-disturbance recovery directly measures recovery rate where suitable events occur, environmental models can extend those observations accurately across space and time, and CSD indicators can provide supporting evidence from changes in vegetation fluctuations. Comparing these estimates across complementary vegetation products can further show whether changing recovery is confined to relatively fast leaf and photosynthetic signals or is also expressed in vegetation water and biomass-related properties. Our comparison shows that across most of the Amazon and African tropical forests, predicted resilience of canopy greenness and photosynthesis increased over 1989-2023, whereas predicted resilience of vegetation water content and aboveground biomass decreased. Across the study domain as a whole, the fitted models link the decreasing resilience trends in CXKu-VOD and L-VOD to trends in the temperature predictors. A single vegetation product therefore captures only part of the change in tropical forest resilience, as vegetation properties can have different recovery dynamics due to different responses to environmental change.

\section{Methods}

\subsection{Study domain and vegetation products}

We analyzed vegetation state and post-disturbance recovery across humid tropical forests from $20^\circ$ S to $20^\circ$ N on a regular $0.25^\circ$ grid. Annual predictions of vegetation state and recovery rate covered 1989 to 2023, whereas disturbance events were detected within each vegetation product's available monthly record. The analysis included three optical products, NDVI (GIMMS), NDVI (MODIS) and contiguous solar-induced chlorophyll fluorescence (CSIF), and three microwave-derived products, GPP (VODCA), CXKu-VOD and L-VOD. This grouping reflects whether the vegetation signal was derived from optical reflectance or fluorescence or from microwave VOD; products within a group need not measure the same vegetation property. The names in brackets (GIMMS, MODIS, VODCA) identify the source dataset, since the same index can be computed for data measured from different instruments. 

The optical products had native source resolutions of $1/12^\circ$ for NDVI (GIMMS) and $0.05^\circ$ for NDVI (MODIS) and CSIF. The NDVI (GIMMS) record from the PKU GIMMS NDVI dataset provides multi-decadal NDVI, a reflectance index of canopy greenness derived from Advanced Very High Resolution Radiometer (AVHRR) observations \citep{li2023pkugimms}. NDVI (MODIS), from the monthly MOD13C2 version 061 dataset, is computed from MODIS reflectance and represents canopy greenness \citep{didan2021mod13c2}. CSIF is a spatially continuous estimate of fluorescence linked to canopy photosynthesis, produced by neural networks trained on Orbiting Carbon Observatory-2 (OCO-2) fluorescence retrievals; we used the clear-sky estimates of CSIF version 2 \citep{zhang2018csif}. We averaged the valid native-resolution cells within each $0.25^\circ$ cell, using an ordinary mean for NDVI (MODIS) and CSIF and an average weighted by overlapping area for NDVI (GIMMS). A native-resolution cell was valid when it held a finite value inside the forest mask, and we kept a $0.25^\circ$ value only when valid native-resolution cells covered at least 80\% of that cell.

The microwave-derived products had native source resolutions of approximately $0.25^\circ$. GPP (VODCA), from version 1 of the VODCA2GPP dataset, estimates gross primary production from Vegetation Optical Depth Climate Archive (VODCA) vegetation optical depth and 2 m temperature \citep{wild2022vodca2gpp}. GPP (VODCA) and CXKu-VOD share VODCA observations. CXKu-VOD, from the VODCA v2 CXKu dataset, combines passive microwave observations from the C, X and Ku bands and measures upper canopy water content dynamics \citep{zotta2024vodca}. L-VOD, from a global L-band equivalent vegetation optical depth dataset, measures L-band vegetation optical depth, which is sensitive to the whole vegetation layer, including woody components, and was reconstructed from microwave brightness temperatures using neural networks trained on an L-band target \citep{skulovich2024lvod}.

To generate the forest mask, we followed Blaschke et al.\citep{blaschke2025bridging} and combined MODIS MCD12C1 version 061 forest cover, human land use \citep{friedl2022mcd12c1} and Hansen Global Forest Change version 1.9 forest loss \citep{hansen2013highres}. We used all grid cells where evergreen broadleaf forest cover was at least 80\% in every year, human land use was 0\% in every year and Hansen forest loss was 10\% or less of the grid-cell area. Human land use comprised cropland, urban land and cropland-natural vegetation mosaics.

\subsection{Empirical recovery rate $\lambda_{\mathrm{emp}}$}

We quantified resilience as the recovery rate after a perturbation, following an engineering resilience definition \citep{Holling1996}. Let $x$ denote a small departure of a vegetation signal from its local equilibrium. Its stochastic relaxation can be represented by an Ornstein-Uhlenbeck process,

\begin{equation}
dx = \lambda x\,dt + \sigma\,dW,
\label{eq:ou}
\end{equation}

where $dW$ is stochastic forcing with amplitude $\sigma$ and $\lambda$ is the recovery rate. When $\lambda<0$, the system relaxes towards equilibrium. More negative values of $\lambda$ indicate faster recovery.

We estimated empirical recovery rates $\lambda_{\mathrm{emp}}$ from detected disturbance and recovery events following the transition detection and recovery fitting method of Smith et al. and Blaschke et al.\citep{smith2022empirical,blaschke2025bridging}. We detected candidate disturbances over each product's full raw masked monthly vegetation record from the difference between adjacent four-month window means. For each month, this difference is computed as the mean of the four preceding months minus the mean of the four months beginning in that month, so that an abrupt drop produced a positive value. We smoothed this difference series with a seven-point, first-order Savitzky-Golay filter and identified local maxima at or above the grid cell's 99th percentile of the smoothed difference as candidates. We excluded the first 60 and final 36 months of each record to leave the pre-event window required for the CSD indicators and the post-event window required for the recovery fit.

We removed the long-term trend from each time series by subtracting a 60-month rolling mean and fitted an ordinary least-squares model containing an intercept, a linear trend and sine-cosine pairs at one, two and three cycles per year. Harmonic deseasoning accommodates variable seasonality and is relatively robust to data gaps \citep{smith2023reliability}.

We then fitted an exponential recovery curve to the detrended and deseasoned vegetation residual, using the 36 months after each detected disturbance event. The fit began at the trough, defined as the minimum within the first eight monthly observations of that window. We estimated the equilibrium as the mean of the residual from the trough through the end of the fitting window. After subtracting this mean, we used nonlinear least squares to fit $a\exp(\lambda_{\mathrm{emp}}t)$ subject to $a\leq0$ and $\lambda_{\mathrm{emp}}\leq0$, with starting values $a=-1$ and $\lambda_{\mathrm{emp}}=-0.1$. Fit quality was the standard $R^2$ between the equilibrium-centered observations and the fitted exponential. 

We defined disturbance events by the following criteria: the event had a local maximum of the smoothed difference at or above the grid cell's 99th percentile outside the excluded margins; the raw series dropped by at least 0.1 times the standard deviation assigned to the corresponding biome and plant functional type group; and a two-sample Kolmogorov-Smirnov test comparing the raw three-year windows before and after the event had $p>0.05$, consistent with the post-event series returning to a distribution similar to that before the event. Following Blaschke et al.\citep{blaschke2025bridging}, we excluded non-physical recovery rates by requiring $\lambda_{\mathrm{emp}}>-3$, and among the remaining candidates we selected the event with the highest $R^2$ per grid cell. We retained this event if it had fit quality $R^2\geq0.4$ and a recovery that was sufficiently resolved within the fitting window ($\lambda_{\mathrm{emp}}<-0.4$), so that the fitted recovery was within 10\% of full recovery on average over the window.

\subsection{Critical slowing down indicators}

We calculated critical slowing down (CSD) indicators from the detrended and deseasoned monthly residuals using the indicator methods of Smith et al. and Blaschke et al.\citep{smith2022empirical,blaschke2025bridging}. For each detected disturbance event, each indicator was calculated in a 60 month window after removing a linear trend within that window. We used the final window ending strictly before the event, so that observations after the disturbance did not contribute to the CSD estimate. Restricting the indicators to the pre-disturbance window avoids using the disturbance and recovery in the indicator itself, but provides a shorter record than Blaschke et al.\citep{blaschke2025bridging}, who calculate each indicator over the whole record. To compare with this definition, we also calculated each indicator from the same residuals over the whole monthly record of each grid cell, for the same events and after removing a linear trend within that record (Table S2b). This whole record calculation includes the disturbance and the post-disturbance recovery from which $\lambda_{\mathrm{emp}}$ is estimated.

We calculated lag-one autocorrelation (AC1), variance (Var), and a generalized least-squares autoregressive restoring rate estimate (GLS), together with their recovery rate forms $\lambda_{\mathrm{AC1}}$, $\lambda_{\mathrm{Var}}$ and $\lambda_{\mathrm{GLS}}$ \citep{smith2022empirical,blaschke2025bridging}. AC1 is the lag-one sample autocorrelation, and Var is the variance within the 60 month window. GLS was estimated using a GLSAR AR(1) regression of the first difference in the vegetation residual on its value in the previous month; the slope was $a_{\mathrm{GLS}}$. Using a monthly time step of $\Delta t=1$ month, we calculated $\lambda_{\mathrm{AC1}}=\ln(\mathrm{AC1})/\Delta t$, $\lambda_{\mathrm{Var}}=-1/(2\mathrm{Var})$ and $\lambda_{\mathrm{GLS}}=\ln(1+a_{\mathrm{GLS}})/\Delta t$. These recovery rate forms were expressed with the same sign convention as $\lambda_{\mathrm{emp}}$, such that more negative values indicate faster recovery.

For each product, we compared $\lambda_{\mathrm{emp}}$ with each CSD indicator across the disturbance events using pairwise-complete Pearson correlations. To account for spatial dependence among events, Tables S2a and S2b report 95\% spatial block bootstrap intervals for these correlations from the pre-disturbance window and the whole record, respectively. We drew contiguous \(5^\circ\) and \(10^\circ\) spatial bootstrap blocks with replacement over 2,000 resamples and used the 2.5th and 97.5th percentiles as the interval bounds.

For comparison with the annual predicted recovery rates, we also calculated $\lambda_{\mathrm{GLS}}$ at each grid cell throughout each product's available monthly record using the same GLSAR AR(1) model in rolling 60 month windows. We estimated a Theil-Sen trend in the resulting full-series $\lambda_{\mathrm{GLS}}$ values over each product's available span and retained a grid cell when $\lambda_{\mathrm{GLS}}$ was defined for at least half of that span (Fig. S5). This differs from the event-level analysis above, which uses the estimate from the final window ending before each disturbance event.

\subsection{Environmental predictors and the random forest models}

For each vegetation product, we used random forest regression models for two analyses. First, we predicted the vegetation state \(V\) from environmental variables \(E\) with a model denoted \(\mathrm{RF}_{V}(E)\), to test how well the environmental data captured spatial and temporal variation in each vegetation product. Second, we predicted the empirical post-disturbance recovery rate \(\lambda_{\mathrm{emp}}\) from \(E\) with a model denoted \(\mathrm{RF}_{\lambda}(E)\), to characterize how recovery varied with environmental conditions and to generate the annual predicted recovery rates \(\lambda_{\mathrm{RF}(E)}\) used in the subsequent analyses. Vegetation state was the annual mean value of the vegetation product at each grid cell, whereas recovery rate models were trained on the disturbance events.

The environmental predictors describe climate and hydrometeorological conditions, terrain, soils and vegetation characteristics (Table S3). We refer to all of these as environmental predictors for brevity. No predictor was computed from any of the six vegetation products or their derived indicators. Climate and hydrometeorological predictors comprised 19 BIOCLIM variables (bio01-bio19) and 12 additional variables derived from TerraClimate (ter01-ter12) \citep{abatzoglou2018terraclimate}, representing temperature, precipitation, potential evapotranspiration, vapor pressure deficit, soil moisture and climatic water deficit. Each climate variable was represented in three forms, representing three time scales: its long-term climatology (1985-2015), its four-year average preceding the reference year, and its value in the preceding year only. For vegetation state, the reference year was the year of the annual vegetation observation; for recovery rate, it was the year of the disturbance event. The four-year average approximated the 60-month CSD timescale using complete calendar years strictly before the reference year. The time-varying predictors for recovery rate models therefore contained no information from the disturbance year or the subsequent recovery period. Representing the climatic variables through multiple summaries and temporal forms produced more than 100 candidate predictors for several hundred disturbance events per product. To reduce the risk of overfitting, we reduced model complexity using random forest variable importance \citep{genuer2010variable}, retaining for each product the smallest top-ranked set reaching 50\% of cumulative importance (28-41 predictors for the recovery rate models and 13-20 for the vegetation state models; Table S1).

The fold-specific models were fitted using scikit-learn's \texttt{RandomForestRegressor} with 500 trees, bootstrap sampling, \texttt{min\_samples\_leaf = 3}, and \texttt{max\_features = max(1, floor(n\_features/3))}. The environmental-only recovery rate model generated the annual predictions \(\lambda_{\mathrm{RF}(E)}\) analyzed below. Three additional configurations tested specific comparisons: a CSD-only model assessed the predictive information contained in the six indicators alone; \(\mathrm{RF}_{\lambda}(E,\mathrm{CSD})\), which added the six CSD indicators to each product's selected environmental predictors without further selection, tested whether they provided additional predictive information; and a climatology-only model used all static predictors and the 31 long-term climatologies, without the four-year and preceding-year forms or predictor selection, to test whether conditions preceding individual disturbances added information beyond the long-term environmental setting. The climatology-only and environmental models used the same events and spatial folds. The CSD-only model and \(\mathrm{RF}_{\lambda}(E,\mathrm{CSD})\) were fitted on the events for which all six CSD indicators were defined, with spatial folds built on those events.

Because nearby observations are spatially dependent, random train-test splits could overstate prediction skill. We therefore evaluated the models using spatial block cross-validation \citep{roberts2017cross,valavi2018blockcv,ploton2020spatial}. The domain was divided into \(0.5^\circ\) blocks, which were randomly assigned to 15 folds across all years; all observations within a block were held out together. For each product and prediction target, we fitted one random forest on the other 14 folds for each held-out fold. Pearson's \(r\) was calculated after pooling the out-of-fold predictions and observations for each product and prediction target. Annual vegetation state and recovery rate predictions were the mean of the 15 fold models rather than predictions from a separate model refitted to all observations. We assessed remaining spatial autocorrelation in the out-of-fold model residuals using Moran's \(I\) between observations up to \(0.5^\circ\) apart, where values near zero indicate little residual spatial structure. For the recovery rate models, Moran's \(I\) ranged from \(0.00\) to \(0.08\), indicating little remaining spatial correlation within the block size and supporting \(0.5^\circ\) blocks for evaluating these models (Table S1). Figure S3 shows these \(0.5^\circ\) cross-validation blocks together with the \(5^\circ\) and \(10^\circ\) blocks used for the spatial bootstrap intervals.

The recovery rate models were trained on disturbance events but applied to every forest grid cell and year. We therefore checked whether the annual predictions required the models to extrapolate, that is, to predict at predictor values outside the ranges represented by the training events. Each training event contributed the environmental predictor values at its grid cell and reference year, so the training events together define the environmental conditions represented in each model's training data. Each model used its own selected predictors, and each temporal form of a climate variable (long-term climatology, four-year average or preceding-year value) entered as a separate predictor. For every selected predictor, we defined the training range as the minimum and maximum of that predictor across the product's training events. Because each recovery rate model used 28-41 selected predictors, coverage for each product, grid cell and year is provided as the fraction of predictors whose annual values fell within their training ranges. A coverage of 1 means that the prediction required no extrapolation in any selected predictor. Coverage was calculated where the forest mask was valid and all selected predictors were finite, then averaged from 1989 to 2023. Across all six products, the median grid-cell coverage was 1.0, and at least 99.1\% of forest grid cells had at least 80\% of selected predictors within their training ranges (Fig. S1).

For the random forests that predicted vegetation recovery rate from environmental predictors, variable importance was summarized as mean decrease in impurity. This measure is the sample-weighted reduction in target variance produced by splits on each predictor across the trees. Importances were averaged across the 15 fold models and renormalized to 100\% within each product (Table S4).

\subsection{Recovery-rate trends and product agreement}

Disturbance events were too sparse and scattered across years to provide a continuous recovery rate series. For each product, \(\mathrm{RF}_{\lambda}(E)\) thus generated annual predicted recovery rates \(\lambda_{\mathrm{RF}(E)}\) from 1989 to 2023. At each grid cell with all 35 annual values, we calculated seven non-overlapping 5-year means and estimated the predicted recovery-rate trend as their Theil-Sen slope. To compare products spatially, we calculated pairwise Pearson correlations across the 8,103 grid cells common to all six models for predicted vegetation state averaged over the full time series, mean \(\lambda_{\mathrm{RF}(E)}\) and the trend in \(\lambda_{\mathrm{RF}(E)}\), after standardizing each product field over this common support.

We applied an analysis of similarities (ANOSIM) to test whether products within the same group (optical vs microwave-derived) agreed more strongly with one another than with products in the other group. For each of the three quantities, pairwise dissimilarity between products was defined as \(1-r\). ANOSIM \(R\) was calculated from the ranked dissimilarities as the difference between the mean between-group and within-group ranks, divided by \(15/2\), with larger positive values indicating stronger separation between the optical and microwave-derived products. The exact permutation test enumerated all 10 balanced partitions of the six products into two groups of three, making 0.10 the minimum attainable \(p\) value. We also tested CXKu-VOD and L-VOD against the other four products. The exact permutation test for this grouping enumerated all 15 partitions of the six products into groups of four and two, making \(1/15\approx0.067\) the minimum attainable \(p\) value.

\subsection{Environmental associations with predicted recovery-rate trends}

To examine how predicted recovery-rate trends were associated with environmental change, we calculated a Theil-Sen trend for each time-varying environmental variable at each grid cell from the same non-overlapping 5-year window means over 1989-2023. For each vegetation product and environmental variable, we then calculated Pearson's \(r\) across the 8,103 common-support grid cells between the predicted recovery-rate trend and the corresponding environmental trend. For each environmental variable, the optical and microwave-derived associations were summarized as the arithmetic mean of the three product-level correlations. For eight climate indices selected from these variables (Table S5), we calculated the difference between group means as the microwave-derived mean correlation minus the optical mean correlation. The eight indices include the annual mean or total of each of the six variables in Fig. 5: annual mean temperature (bio01), annual total potential evapotranspiration (ter01), annual mean vapor pressure deficit (ter04), annual total climatic water deficit (ter11), annual precipitation (bio12) and annual mean soil moisture (ter08). They also include the mean diurnal range (bio02), the most important temperature variable in four of the six recovery rate models, with importance taken as the mean decrease in impurity summed over its temporal forms (Table S4). The eighth index is total climatic water deficit of the driest quarter (ter12), the dry-season counterpart of annual total climatic water deficit (ter11). Whereas the annual total sums the deficit over the whole year, the driest-quarter total captures water stress during the dry season. The two deficit indices give nearly the same difference between group means (+0.66 for ter11 and +0.70 for ter12; Table S5). For the same eight indices, we also calculated the mean of the CXKu-VOD and L-VOD correlations minus the mean of the correlations of the other four products. Its 95\% intervals were calculated in the same way as those for the microwave-derived minus optical difference, described below.

To test whether this difference depended on any single product, we repeated the calculation after excluding each product in turn (Table S5). This also tested the influence of GPP (VODCA), whose construction includes 2 m temperature. To account for spatial dependence, 95\% intervals for the differences from all six products and from each product exclusion were calculated from 2,000 spatial-block bootstrap resamples. Contiguous \(5^\circ\) and \(10^\circ\) bootstrap blocks were each drawn with replacement, with the same resampled blocks used for all products within each replicate.

To distinguish the temperature association from associations with covarying water-related environmental changes, we calculated partial correlations for annual mean temperature (bio01), annual mean vapor pressure deficit (ter04), annual mean soil moisture (ter08) and annual precipitation (bio12). For each product, the partial correlation between the predicted recovery-rate trend and each environmental trend controlled for the other three. We additionally examined precipitation associations separately for wetter and drier forests, divided at a mean annual precipitation of 1,800 mm yr\(^{-1}\) over 1989-2023 (Supplementary Figs. S6 and S7). Because predicted recovery rate was itself estimated from environmental conditions, these correlations describe associations represented by the fitted models rather than independent causal effects of environmental change. The historical counterfactual experiments described in the next subsection test how much of each product's predicted recovery-rate trend depends on the 1989-2023 trends in the temperature predictors, the precipitation predictors or all climate predictors (Table S6).

\subsection{Counterfactual warming scenario}

\label{sect:counterfactual}
We compared predictions under observed and \(+2\,^\circ\mathrm{C}\) climate by applying the same trained random forests that predict vegetation recovery rate from environmental predictors to the observed and \(+2\,^\circ\mathrm{C}\) predictors for the same grid cells and years. The \(+2\,^\circ\mathrm{C}\) predictor set was calculated from the TerraClimate \(+2\,^\circ\mathrm{C}\) pattern-scaled climate, produced by the TerraClimate providers \citep{abatzoglou2018terraclimate} following the method of Qin et al.\citep{qin2020agricultural}. In this product, \(+2\,^\circ\mathrm{C}\) denotes a global mean warming of \(2\,^\circ\mathrm{C}\) above pre-industrial conditions. For each grid cell, calendar month and climate variable, the providers used the CMIP6 ensemble-median local changes in the monthly mean and in interannual variability per degree of global warming to adjust each monthly value of the observation-based TerraClimate record. In the method of Qin et al.\citep{qin2020agricultural}, the monthly mean values were simply shifted via offsetting the observed mean, while the projected change in interannual variability was achieved by a multiplicative rescaling of each month's departure from that mean. Local changes therefore differ among grid cells and from \(2\,^\circ\mathrm{C}\), and the adjusted record retains the observed sequence of interannual variability. We used the providers' \(+2\,^\circ\mathrm{C}\) monthly fields of maximum and minimum temperature, precipitation, vapor pressure deficit, potential evapotranspiration, soil moisture and climatic water deficit, and calculated the BIOCLIM and TerraClimate predictors from them with the same code as for observed climate. For each product, we retained a fixed set of grid cells with finite predictor values in every year under both conditions. We summarized the annual spatial mean \(\lambda_{\mathrm{RF}(E)}\), estimated its Theil-Sen trend under observed climate and calculated the period-mean shift under \(+2\,^\circ\mathrm{C}\) relative to observed climate (Fig. 6). We assessed predictor coverage under \(+2\,^\circ\mathrm{C}\) using the same training ranges as for the observed predictions (Fig. S2).

To test how the predictions responded to temperature and precipitation separately (Table S6), we applied the same trained \(\mathrm{RF}_{\lambda}(E)\) models to three further sets of modified predictors. In historical experiments (H), we removed the linear 1989-2023 trend at each grid cell from the four-year and preceding-year forms of one predictor group, kept each predictor's 1989-1993 mean, and left the climatologies and static predictors unchanged. In \(+2\,^\circ\mathrm{C}\) experiments, we either set the climatology, four-year and preceding-year forms of one predictor group to their \(+2\,^\circ\mathrm{C}\) values while keeping the other predictors observed (S1), or returned one group to its observed values while keeping the other predictors at \(+2\,^\circ\mathrm{C}\) (S2). The predictor groups were temperature (bio01-bio11), precipitation (bio12-bio19) and all climate predictors together. For the historical experiments, we report the change in the mean of the per-cell Theil-Sen trends of the seven 5-year means. For the \(+2\,^\circ\mathrm{C}\) experiments, we report the mean difference over 1989-2023 between the predictions with modified predictors and the reference predictions under observed (S1) or \(+2\,^\circ\mathrm{C}\) (S2) climate. All values were calculated over the 8,103 grid cells common to all six products.

\section{Data and code availability}

Code generated for this study will be made available through https://github.com/TUM-PIK-ESM. Input datasets are publicly available from the original sources cited.

\section{Acknowledgements}

This study received support from the European Space Agency Climate Change Initiative (ESA-CCI) Tipping Elements SIRENE project (contract no. 4000146954/24/I-LR). This is ClimTip contribution \#N; the ClimTip project has received funding from the European Union's Horizon Europe research and innovation programme under grant agreement No. 101137601: Funded by the European Union. Views and opinions expressed are however those of the author(s) only and do not necessarily reflect those of the European Union or the European Climate, Infrastructure and Environment Executive Agency (CINEA). Neither the European Union nor the granting authority can be held responsible for them. NB acknowledges funding by the Volkswagen Foundation.

\bibliographystyle{naturemag}
\bibliography{refs}

\end{document}